\documentclass[trackchanges]{aastex701}

\usepackage{amsmath}
\usepackage{booktabs}
\usepackage{array}

\defcitealias{liu2024unraveling}{I}

\begin{document}

\title{Comet C/2022 E3 (ZTF) after Perihelion: Dust Production and Ice Sublimation}
\shorttitle{C/2022 E3 (ZTF) after Perihelion}
\shortauthors{Liu et al.}

\author{Bin Liu}
\affiliation{State Key Laboratory of Lunar and Planetary Sciences, Macau University of Science and Technology, Taipa, Macau 999078, People's Republic of China}
\email{replace-bin-liu@invalid.invalid} 

\author{Xiaoping Zhang}
\affiliation{State Key Laboratory of Lunar and Planetary Sciences, Macau University of Science and Technology, Taipa, Macau 999078, People's Republic of China}
\email[show]{xpzhangnju@gmail.com}

\author{Wenqi Guo}
\affiliation{School of Aeronautics and Astronautics, Shenzhen Campus of Sun Yat-sen University, Shenzhen, Guangdong 518107, People's Republic of China}
\email{replace-wenqi-guo@invalid.invalid} 

\author{Zizhe Cai}
\affiliation{School of Aeronautics and Astronautics, Shenzhen Campus of Sun Yat-sen University, Shenzhen, Guangdong 518107, People's Republic of China}
\email{replace-zizhe-cai@invalid.invalid} 

\author{Xiaodong Liu}
\affiliation{School of Aeronautics and Astronautics, Shenzhen Campus of Sun Yat-sen University, Shenzhen, Guangdong 518107, People's Republic of China}
\email{replace-xiaodong-liu@invalid.invalid} 

\author{Man-To Hui}
\affiliation{Shanghai Astronomical Observatory, Chinese Academy of Sciences, No. 80 Rd Nandan, Shanghai 200030, Mainland China}
\email{replace-man-to-hui@invalid.invalid} 

\begin{abstract}
We investigate the post-perihelion activity of comet C/2022 E3 (ZTF) using nine epochs of Zwicky Transient Facility imaging from 2023 January 23 to March 17 and published spatially resolved H$_2$O observations from February 9. The effective scattering cross-section within projected aperture radii of 4000--16000~km declined by factors of 2.4--2.9. Dust-dynamical modeling reproduces the main morphological and photometric trends. For the adopted grain-size distribution and ejection-speed law, the inferred dust production decreases from approximately $1.4\times10^3$~kg~s$^{-1}$ near perihelion to $4.6\times10^2$~kg~s$^{-1}$ about 60 days later, approximately following $\dot{M}_{\rm d}\propto r_{\rm H}^{-3.3}$ outside a candidate early-February enhancement. An inferred increase of 10--15\% around February 9 coincides with a steeper radial surface-brightness profile, consistent with a temporary increase in dust supply to the inner coma. At the same epoch, the H$_2$O rotational-temperature profile shows an antisunward-displaced warm region. An asymmetric distributed-source model can account for this feature, with a preferred effective half-release distance of approximately 300~km. Thermophysical calculations indicate that this release scale can be matched by pure-ice grains with initial radii of order $1~\mu\mathrm{m}$. Assigning the entire February 9 scattering cross-section within 4000~km to these grains yields a characteristic sublimation rate equivalent to approximately 20\% of the measured water production.
\end{abstract}


%

\section{Introduction}
The long-period comet C/2022~E3 (hereafter E3) attracted widespread attention because it reached naked-eye brightness in early 2023 \citep{liu2024unraveling}. Given its perihelion distance of 1.11~au and close approach to Earth at 0.28~au, comet E3 was included in the category of near-Earth comets \citep{bolin2022comet,liu2024unraveling}. Comet E3 was first discovered by the Zwicky Transient Facility on 2 March 2022 at a heliocentric distance of 4.3~au \citep{bolin2022comet}, and its orbital characteristics indicate that it originated from the Oort Cloud. As comet E3 approached the Sun, its appearance evolved in response to increasing activity levels. Specifically, the inner coma displayed emission from carbon-bearing molecules, producing the green appearance \citep{borsovszky2021photodissociation,bolin2024palomar,mugrauer2023follow}. In addition, comet E3 displayed a dust tail and an ion tail, with their orientations lying nearly in the antisolar direction \citep{wellbrock2025observations}. Examination of the ion tail of comet E3 indicated that the observed disconnection was likely triggered by magnetic reconnection initiated when comet E3 crossed the heliospheric current sheet \citep{wellbrock2025observations}. 

Investigating the nuclear properties of comet E3 reveals a rotational period constrained between 8.49 and 8.7 h \citep{manzini2023rotation,knight2023rotation}. Regarding gas composition, comet E3’s volatile activity increased as its heliocentric distance decreased. \citet{jehin2022trappist, jehin2022trappist1} reported that the OH production rate rose from \((1.54\pm1.24) \times 10^{28}\ \mathrm{s^{-1}}\) in October 2022 to \((3.51 \pm2.03) \times 10^{28}\ \mathrm{s^{-1}}\) in December. For parent volatiles, HCN production rates were measured at $(8.30 \pm 1.14) \times 10^{25}$\,s$^{-1}$ in mid-January and $(3.91 \pm 0.84) \times 10^{25}$\,s$^{-1}$ in early February, with the abundance relative to water remaining consistent at approximately 0.13\% during both epochs \citep{li2025hydrogen}. Observations showed that CH$_3$OH exhibited an abundance of roughly 1.5\% relative to water, whereas CO and H$_2$S appeared depleted \citep{biver2024chemical,manna2024alma}. Furthermore, measurements of carbon-chain species on 10 March 2023 yielded production rates for CN, C$_3$, and C$_2$ of $(5.43 \pm 0.11) \times 10^{25}$\,s$^{-1}$, $(2.01 \pm 0.04) \times 10^{24}$\,s$^{-1}$, and $(3.08 \pm 0.50) \times 10^{25}$\,s$^{-1}$, respectively \citep{bolin2024palomar}.

Ever since its discovery, comet E3 has exhibited prominent dust activity. In our previous study (\citealt{liu2024unraveling}, hereafter Paper \citetalias{liu2024unraveling}), we analyzed the pre-perihelion dust environment of comet E3 and found that the coma brightness indicated a phase of unsteady activity between July and October 2022. Numerical modeling suggested that the ejection velocity of dust particles follows the relation $v_{\rm ej}(a)=139(a/1~\mu{\rm m})^{-1/2}~{\rm m~s^{-1}}$. Additionally, the component of ejection velocity perpendicular to the orbital plane was found to scale as $v_{\perp} \propto 80 \beta^{1/2}~{\rm m~s^{-1}}$. Under the assumption of a spherical nucleus, we constrained the effective radius to a lower limit of $0.81 \pm 0.07$\,km. During this period of increasing dust production, we inferred a water production rate of $368 \pm 72$\,kg\,s$^{-1}$ for October, implying a minimum equilibrium sublimation area of $8.2 \times 10^6$\,m$^2$. In terms of activity characteristics during the observational epoch, comet E3 shares more similarities with short-period comets than with typical long-period comets. The Zwicky Transient Facility observations of comet E3 extend to 17 March 2023, roughly two months after perihelion. The post-perihelion contraction of the coma and tail documents a decline in activity \citep{jayakrishnan2023tracking}. Contemporaneous gas observations provide an independent view of the activity. Spatially resolved iSHELL measurements obtained on 2023 February 9 show an H$_2$O rotational-temperature profile with an off-nucleus warm region on the antisunward side and more gradual cooling in that direction \citep{roth2026coma}. Subsequent JWST observations on 2023 February 28 and March 1 also revealed higher H$_2$O rotational temperatures in the antisunward coma than in the sunward coma, possibly due to more efficient adiabatic cooling in the sunward direction \citep{milam2026jwst}.

\begin{figure}
	\centering
	\includegraphics[width=0.7\columnwidth]{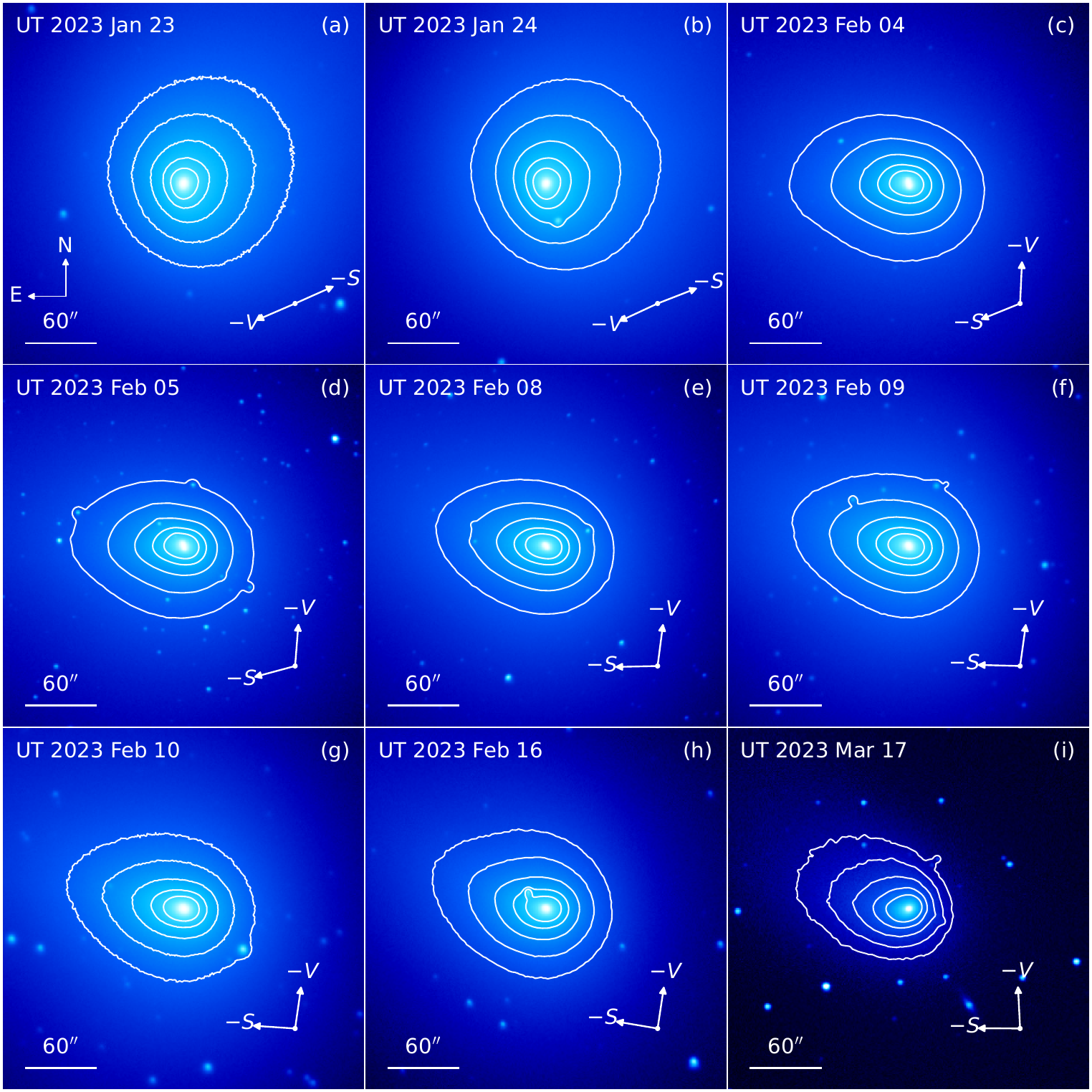}
	\caption{ZTF images of comet E3 at nine epochs, displayed using a blue asinh stretch with five overlaid white isophotal contours in each panel. The arrows indicate the projected antisolar direction ($-S$) and the negative heliocentric velocity vector ($-V$). The scale bars correspond to $60''$.}
	\label{ObsImag}
\end{figure}
In this paper, we combine multi-epoch ZTF imaging with time-dependent dust-dynamical modeling to characterize the post-perihelion production history of E3 and examine a candidate short-lived enhancement. We then use the published H$_2$O temperature profile to constrain a distributed-source scale, compare it with icy-grain thermophysical calculations, and examine the implications for the water budget and nucleus activity. Sect.~\ref{Data} describes the observations and data reduction. Sect.~\ref{Results} presents the coma colors and fixed physical-aperture photometry. Sect.~\ref{discussion} examines the post-perihelion dust evolution, H$_2$O spatial structure, icy-grain properties, and water budget. Sect.~\ref{CONCLUSIONS} summarizes the principal conclusions.

\section{Data}
\label{Data}
The observational data for comet C/2022 E3 (ZTF) were retrieved from the Zwicky Transient Facility (ZTF) public archive. The project operates on the 48-inch Schmidt telescope at Palomar, where a wide-angle detector records each exposure over an area of about $47~\mathrm{deg}^2$ with an angular scale close to $1\arcsec$ for each pixel \citep{graham2019zwicky}. In this work, we selected nine epochs of ZTF $g-$band images obtained between January and March 2023 (see Fig.~\ref{ObsImag}). Each exposure has an integration time of 30\,s. All frames were trimmed to a field of $450\arcsec \times 450\arcsec$ to ensure uniform comparison of the cometary morphology. For display in figure, we applied an inverse hyperbolic sine stretch to improve the visibility of the coma morphology. Five isophotal contours were overlaid on each image, with the contour levels selected independently for each epoch. The observing geometry for each epoch is summarized in Table~\ref{tab:observing_geometry}, including the heliocentric and geocentric distances, phase angle, projected antisolar and negative-velocity position angles, orbital-plane angle, and true anomaly.
\begin{table*}
	\centering
	\caption{Observing geometry of C/2022 E3 (ZTF).}
	\label{tab:observing_geometry}
	
	\renewcommand{\arraystretch}{1.25}
	\setlength{\tabcolsep}{12pt}
	\begin{tabular}{lcccccccc}
		\hline
		Date & DFP & $r_{\rm H}$ & $\Delta$ & $\alpha$ & PsAng & PsAMV & PlAng & $\nu$ \\
		& (day) & (au) & (au) & (deg) & (deg) & (deg) & (deg) & (deg) \\
		\hline
		2023/01/23 & 10 & 1.1259 & 0.4167 & 59.78 & 294.1 & 113.4 & 0.2  & 12.0 \\
		2023/01/24 & 11 & 1.1283 & 0.3949 & 58.93 & 291.3 & 115.0 & -2.1 & 13.2 \\
		2023/02/04 & 22 & 1.1708 & 0.2963 & 45.43 & 112.1 & 357.4 & -41.7 & 25.5 \\
		2023/02/05 & 23 & 1.1755 & 0.3064 & 45.63 & 105.1 & 355.5 & -44.1 & 26.6 \\
		2023/02/08 & 26 & 1.1913 & 0.3539 & 47.32 & 91.3  & 352.6 & -47.5 & 29.7 \\
		2023/02/09 & 27 & 1.1976 & 0.3763 & 48.04 & 88.5  & 352.1 & -47.6 & 30.8 \\
		2023/02/10 & 28 & 1.2037 & 0.3993 & 48.67 & 86.2  & 351.8 & -47.5 & 31.8 \\
		2023/02/16 & 34 & 1.2434 & 0.5571 & 50.53 & 80.4  & 351.4 & -44.1 & 37.7 \\
		2023/03/17 & 63 & 1.4981 & 1.4150 & 39.81 & 89.6  & 2.9   & -32.4 & 60.9 \\
		\hline
	\end{tabular}
	
	\vspace{2pt}
	
	\begin{minipage}{0.86\textwidth}
		\footnotesize
		\textit{Note.} DFP is the number of days from perihelion, which occurred on 2023 January 12.8. $r_{\rm h}$ and $\Delta$ are the heliocentric and geocentric distances, respectively, and $\alpha$ is the solar phase angle. PsAng and PsAMV denote the position angles of the projected antisolar direction and the projected negative heliocentric velocity vector, respectively. PlAng is the orbital-plane angle, and $\nu$ is the true anomaly.
	\end{minipage}
	
\end{table*}


\section{Results}
\label{Results}
\subsection{Color}
\label{morphology}
Fig. \ref{ObsImag} shows the morphology of comet E3 on different observation dates. The -S and -V symbols marked in the upper right corner of each panel indicate the direction against the Sun and the direction against the velocity vector. E3 exhibits a relatively symmetric inner coma. As the coma expands outward, the dust particles within it are gradually pushed away from the Sun under the action of radiation pressure, thus forming the dust tail. Over time, the orientation of comet E3's tail gradually changed from the initial northwest to the southwest and remained consistently between the -S and -V vectors. 

To complement the morphological analysis, we examined the spatial color distribution of the coma using paired $g$- and $r$-band images obtained on 2023 January 23 and 24 and February 5, 9, and 16. The remaining four epochs lacked corresponding $r$-band observations and were therefore excluded from the color analysis. The time intervals between the paired exposures ranged from 27 to 137 minutes. For each epoch, the images in the two filters were first matched to a common point-spread function (PSF) to minimize seeing-induced differences in the radial brightness distribution. Surface brightness was initially measured in concentric annuli centered on the photocenter, each 1000~km wide. The median intensity within each annulus was adopted to reduce the influence of asymmetric coma structures and contaminating field sources, and the sky background in each band was measured from an annulus between 20000 and 40000 km. The resulting intensities were then averaged in pairs to form 2000~km radial bins.

\begin{figure}
	\centering
	\includegraphics[width=0.5\columnwidth]{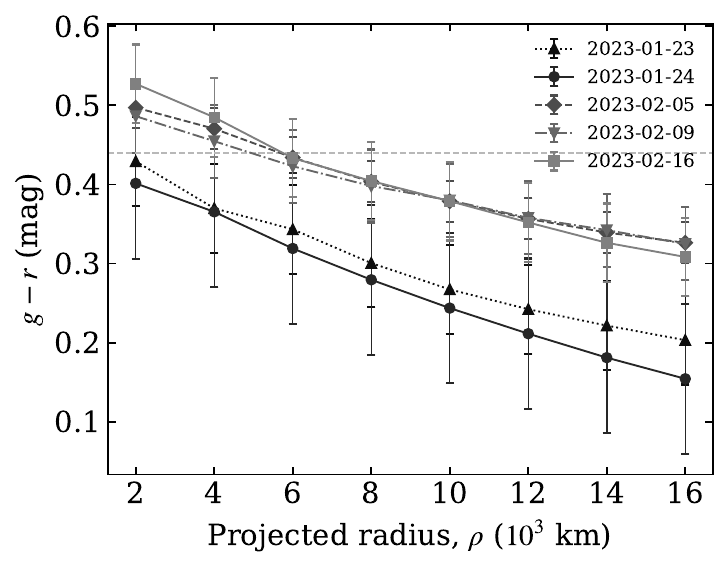}
	\caption{Radial $g-r$ color profiles of comet E3 on 2023 January 23 and 24 and February 5, 9, and 16. The horizontal dashed line indicates the solar color, $g-r\simeq0.44$. Error bars represent the photometric uncertainties.}
	\label{ComaSur}
\end{figure}

The resulting radial color profiles are shown in Fig.~\ref{ComaSur}. All five epochs show a decrease in $g-r$ with increasing projected distance, indicating consistent radial blueing of the coma. On January 24, $g-r$ decreases from $0.41\pm0.09$ at $\rho=2000$ km to $0.16\pm0.09$ at $\rho=16000$ km. A similar decrease is observed on February 16, from $0.53\pm0.05$ to $0.31\pm0.05$ over the same range. The February 5, 9, and 16 profiles are generally redder than those obtained on January 23 and 24. The solar color, $g-r\simeq0.44$ \citep{willmer2018absolute}, is shown for reference.
	
One possible explanation for the radial blueing is sublimation-driven disaggregation of ice-bearing aggregates, releasing small refractory fragments into the coma. If these fragments have bluer scattering colors than their parent aggregates, size-dependent outward transport could increase their relative contribution at larger projected distances, producing the observed radial blueing. The generally redder colors in February could reflect a reduced relative contribution from this fragment population, owing to weaker replenishment and continued outward transport. A contribution from spatially varying gaseous emission to the broadband color cannot be excluded.



\begin{table*}
	\centering
	\caption{Fixed physical-aperture photometry of C/2022 E3 (ZTF).}
	\label{tab:fixed_aperture_photometry}
	
	\footnotesize
	\renewcommand{\arraystretch}{1.3}
	\setlength{\tabcolsep}{3.5pt}
	
	\begin{tabular}{lccc ccc ccc}
		\hline
		Date &
		\multicolumn{3}{c}{$\rho=4000$ km} &
		\multicolumn{3}{c}{$\rho=8000$ km} &
		\multicolumn{3}{c}{$\rho=16000$ km} \\
		\cmidrule(lr){2-4}
		\cmidrule(lr){5-7}
		\cmidrule(lr){8-10}
		& $m$ & $H$ & $C_e$
		& $m$ & $H$ & $C_e$
		& $m$ & $H$ & $C_e$ \\
		
		& (mag) & (mag) & ($10^3$ km$^2$)
		& (mag) & (mag) & ($10^3$ km$^2$)
		& (mag) & (mag) & ($10^3$ km$^2$) \\
		\hline
		
		2023/01/23
		& $9.92\pm0.04$ & $9.89\pm0.04$ & $1.96\pm0.08$
		& $9.06\pm0.04$ & $9.03\pm0.04$ & $4.33\pm0.17$
		& $8.21\pm0.04$ & $8.18\pm0.04$ & $9.41\pm0.37$ \\
		
		2023/01/24
		& $9.97\pm0.10$ & $10.08\pm0.10$ & $1.64\pm0.15$
		& $9.11\pm0.10$ & $9.22\pm0.10$ & $3.64\pm0.33$
		& $8.27\pm0.10$ & $8.37\pm0.10$ & $7.91\pm0.71$ \\
		
		2023/02/04
		& $9.22\pm0.05$ & $10.25\pm0.05$ & $1.41\pm0.06$
		& $8.41\pm0.05$ & $9.44\pm0.05$ & $2.95\pm0.13$
		& $7.63\pm0.05$ & $8.66\pm0.05$ & $6.06\pm0.26$ \\
		
		2023/02/05
		& $9.31\pm0.02$ & $10.25\pm0.02$ & $1.40\pm0.02$
		& $8.48\pm0.02$ & $9.42\pm0.02$ & $3.03\pm0.04$
		& $7.68\pm0.02$ & $8.62\pm0.02$ & $6.30\pm0.09$ \\
		
		2023/02/08
		& $9.59\pm0.02$ & $10.14\pm0.02$ & $1.55\pm0.03$
		& $8.81\pm0.02$ & $9.36\pm0.02$ & $3.18\pm0.07$
		& $8.04\pm0.02$ & $8.59\pm0.02$ & $6.49\pm0.14$ \\
		
		2023/02/09
		& $9.73\pm0.04$ & $10.12\pm0.04$ & $1.58\pm0.06$
		& $8.95\pm0.04$ & $9.34\pm0.04$ & $3.25\pm0.13$
		& $8.18\pm0.04$ & $8.57\pm0.04$ & $6.63\pm0.27$ \\
		
		2023/02/10
		& $9.96\pm0.05$ & $10.19\pm0.05$ & $1.48\pm0.06$
		& $9.21\pm0.05$ & $9.43\pm0.05$ & $3.00\pm0.12$
		& $8.44\pm0.05$ & $8.67\pm0.05$ & $6.06\pm0.25$ \\
		
		2023/02/16
		& $10.80\pm0.05$ & $10.18\pm0.05$ & $1.50\pm0.06$
		& $10.01\pm0.05$ & $9.39\pm0.05$ & $3.10\pm0.13$
		& $9.24\pm0.05$ & $8.62\pm0.05$ & $6.31\pm0.27$ \\
		
		2023/03/17
		& $13.59\pm0.03$ & $10.84\pm0.03$ & $0.81\pm0.03$
		& $12.80\pm0.03$ & $10.05\pm0.03$ & $1.67\pm0.05$
		& $12.07\pm0.03$ & $9.32\pm0.03$ & $3.28\pm0.10$ \\
		
		\hline
	\end{tabular}
	
	\vspace{5pt}
	
	\begin{minipage}{0.96\textwidth}
		\footnotesize
		\textit{Note.}
		$m$ and $H$ are the apparent and absolute magnitudes, respectively, and $C_e$ is the effective scattering cross-section.
	\end{minipage}

\end{table*}

\subsection{Photometry}
\label{photometry}
To characterize the temporal evolution of the dust activity of comet E3, we performed aperture photometry on the $g$- band images at all selected epochs using circular apertures with fixed projected radii of $\rho = 4000$, $8000$, and $16000$~km. For each epoch, the corresponding angular aperture radii were calculated from the geocentric distance, such that the photometry samples the same projected physical scales in the coma despite the changing observing geometry. The same background annulus adopted for the color measurements was used to estimate the sky level and its associated uncertainty. To reduce contamination from field stars, we employed a masking procedure combined with local background interpolation to generate star-free images before flux extraction.

The measured apparent magnitudes, $m$, were reduced to the absolute magnitude $H$ at unit heliocentric and geocentric distances ($r_{\rm H}$ and $\Delta$) and zero phase angle ($\alpha$) by
\begin{equation}
    H = m - 5 \log_{10}(r_{\rm H} \Delta) - \Phi(\alpha),
    \label{eq:absmag}
\end{equation}
where $r_{\rm H}$ and $\Delta$ are in au. The phase function $\Phi(\alpha)$ corrects for the geometric variation of brightness. Adopting the linear approximation from \citet{liu2024unraveling}, we used $\Phi(\alpha) = \Gamma \alpha$, with a phase coefficient $\Gamma = 0.028$\,mag\,deg$^{-1}$.

Assuming that the measured $g$-band flux is dominated by dust-scattered sunlight, we calculated the effective scattering cross-section, $C_e$, as
\begin{equation}
    C_e = \frac{\pi r_0^2}{p} 10^{0.4(m_{\odot, \lambda} - H)},
    \label{eq:cross_section}
\end{equation}
where $r_0 = 1.496 \times 10^8$\,km (1\,au). The geometric albedo $p$ was adopted from \citet{liu2024unraveling}. The parameter $m_{\odot, \lambda}$ represents the apparent magnitude of the Sun at 1\,au in the respective filter. Based on the absolute solar magnitudes from \citet{willmer2018absolute}, we adopted $m_{\odot,g}$ values of $-26.5$. The photometric results, including apparent and absolute magnitudes as well as the effective dust scattering cross-section, are summarized in Table~\ref{tab:fixed_aperture_photometry}. The photometric uncertainties were estimated by propagating the aperture flux errors, including sky background noise, uncertainty in the estimated background level, and source Poisson noise. The photometric calibration scatter was added in quadrature.

The fixed-aperture measurements show an overall fading of the coma
during the post-perihelion observing interval. At all three projected
aperture radii, $H$ increases between 23 January and 17 March,
corresponding to a decrease in the effective scattering cross-section.
For $\rho=4000$~km, $C_e$ decreases from
$(1.96\pm0.08)\times10^3$~km$^2$ on 23 January to
$(0.81\pm0.03)\times10^3$~km$^2$ on 17 March. Over the same interval,
$C_e$ decreases from $(4.33\pm0.17)\times10^3$ to
$(1.67\pm0.05)\times10^3$~km$^2$ for the 8000~km aperture, and from
$(9.41\pm0.37)\times10^3$ to $(3.28\pm0.10)\times10^3$~km$^2$ for the
16000~km aperture. These changes correspond to decreases by factors of
approximately 2.4, 2.6, and 2.9, respectively. The long-term decline is not strictly monotonic. From 4 to 16 February,
$C_e$ remains within a comparatively narrow range at all three aperture
sizes, marking a temporary departure from the overall fading trend. For example, within the 16000~km aperture, $C_e$ varies between 
approximately $6.1\times10^3$ and $6.6\times10^3$~km$^2$ during this interval, 
compared with $9.41\times10^3$~km$^2$ on 23 January and $3.28\times10^3$~km$^2$ on 17 March. Similar variations are seen in the 4000 and 8000~km apertures. Despite the epoch-to-epoch variations, doubling the projected aperture radius generally produces an approximately twofold increase in $C_e$, corresponding to $C_e(<\rho)\propto\rho$ over 4000--16000~km. This scaling remains broadly similar throughout the observing interval.

\section{Discussion}
\label{discussion}
\subsection{Constraints on the dust-production rate}
\label{Dust properties}
The temporal evolution of the dust environment of comet E3 was investigated using a numerical dust-dynamical model that generates synthetic dust distributions at each observing epoch. The dynamical framework follows \citet{liu2016dynamics} and its subsequent extensions \citep{liu2024unraveling,liu2025great,liu2025physical}. For the present analysis, we extended this framework to include an explicitly time-dependent dust-production rate. This extension allows particles released during different time intervals to be propagated to each observing epoch, so that the dust-production history can be constrained by the multi-epoch morphology and photometry.

After release from the nucleus, dust particles were assumed to move under the combined effects of solar gravity and solar radiation pressure, while the gravitational influence of the nucleus was neglected. The equation of motion in the heliocentric inertial frame is
\begin{equation}
\frac{d^{2}\boldsymbol{r}}{dt^{2}}
=
-\frac{GM_{\odot}(1-\beta)}{r^{3}}\boldsymbol{r},
\label{eq:dust_eom}
\end{equation}
where $\boldsymbol{r}$ is the heliocentric position vector of a dust particle and $\beta$ is the ratio of the solar-radiation-pressure force to solar gravity. For spherical grains, $\beta$ is related to the grain radius through $\beta = \frac{C_{\rm pr}Q_{\rm pr}} {2\rho_{\rm d}a}$, where $C_{\rm pr}=1.19\times10^{-3}~{\rm kg\,m^{-2}}$, $Q_{\rm pr}$ is the radiation-pressure efficiency, $\rho_{\rm d}$ is the bulk density of the grains, and $a$ is the particle radius. We adopted $Q_{\rm pr}=1$ and $\rho_{\rm d}=500~{\rm kg\,m^{-3}}$. The dust grains were represented by a differential power-law size distribution, $n(a)\,da \propto a^{-s}\,da$, where $s$ is the
size-distribution index. Based on the dust constraints derived in
\citet{liu2024unraveling}, we adopted $s=3.5$ and a particle-size range
of $1~\mu{\rm m} \leq a \leq 1~{\rm mm}$. We adopted a size-dependent ejection speed, $v_{\rm ej}(a)=139(a/1~\mu{\rm m})^{-1/2}~{\rm m~s^{-1}}$, which is used consistently throughout the present dust and grain calculations.

\begin{figure*}
	\centering
	\includegraphics[width=\columnwidth]{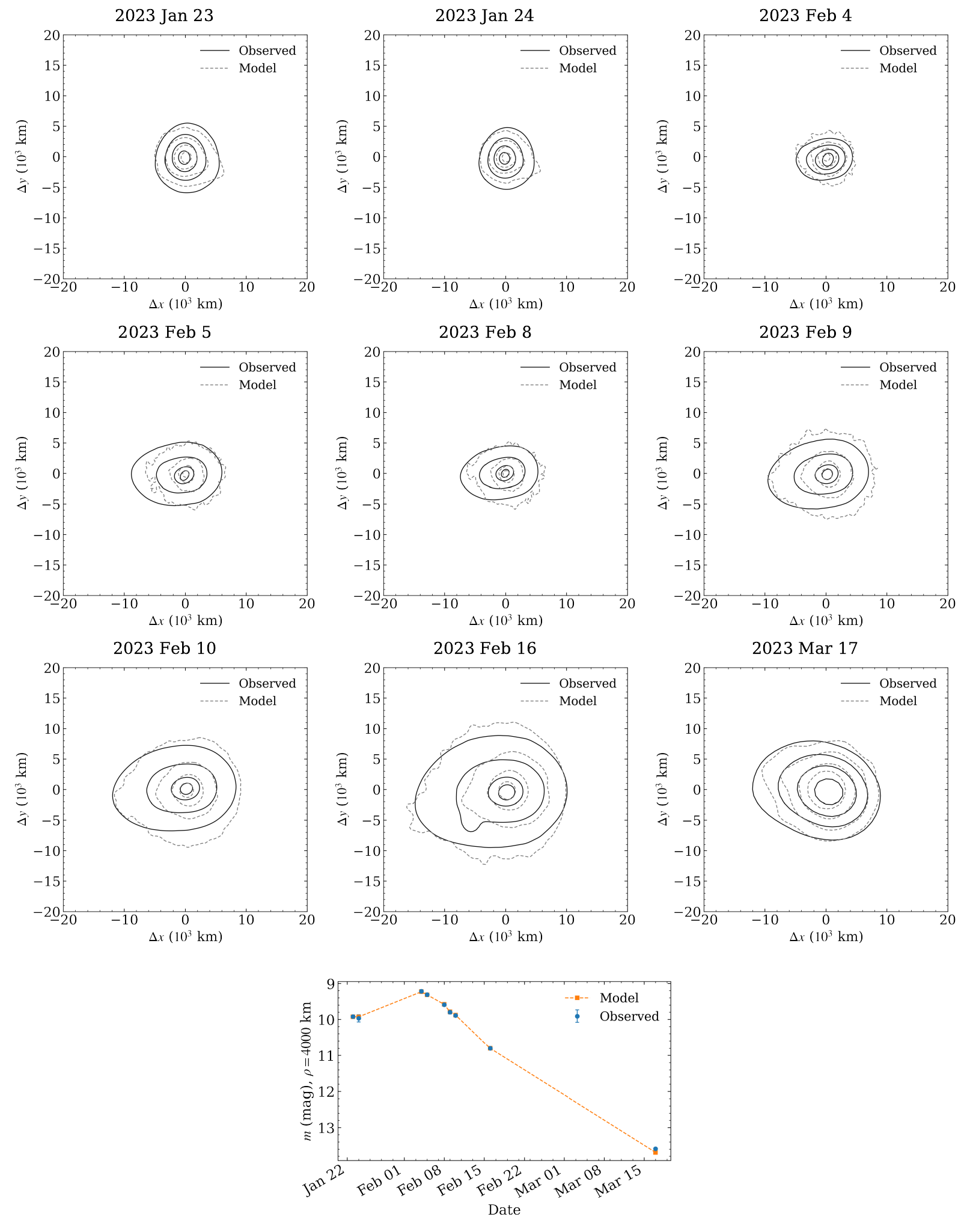}
	\caption{Comparison of the observed and modeled coma evolution. The upper panels show the observed and modeled isophotal contours at the nine ZTF epochs. The lower panel compares the observed and modeled apparent magnitudes within $\rho=4000$~km.}
	\label{ComaSur_MODEL}
\end{figure*}
The pre-perihelion production history was adopted from the activity law
derived in \citet{liu2024unraveling}. From perihelion onward, the
dust-production rate, $\dot{M}_{\rm d}(t)$, was allowed to vary with time. We first adjusted the production rate sequentially from earlier to later epochs, propagating each change forward to subsequent observations. The resulting production history was then refined iteratively by comparing both the synthetic isophotal morphology and the aperture-integrated magnitude within $\rho=4000$~km with the observations over the full observing sequence. Iteration continued until a single production history provided a broadly consistent description of both observables. We therefore regard the resulting history as a representative forward-model solution rather than a unique inversion of the dust-emission history. The inferred dust-production rates remain conditional on the adopted broadband photometric and dust-scattering assumptions. Fig.~\ref{ComaSur_MODEL} compares the observed and modeled coma morphology and photometric evolution. The model broadly reproduces the multi-epoch isophotal structure, while the synthetic photometry closely follows the observed apparent magnitudes within $\rho=4000$~km, including the early-February departure from the overall fading trend.

\begin{figure}
\centering      \includegraphics[width=0.4\columnwidth]{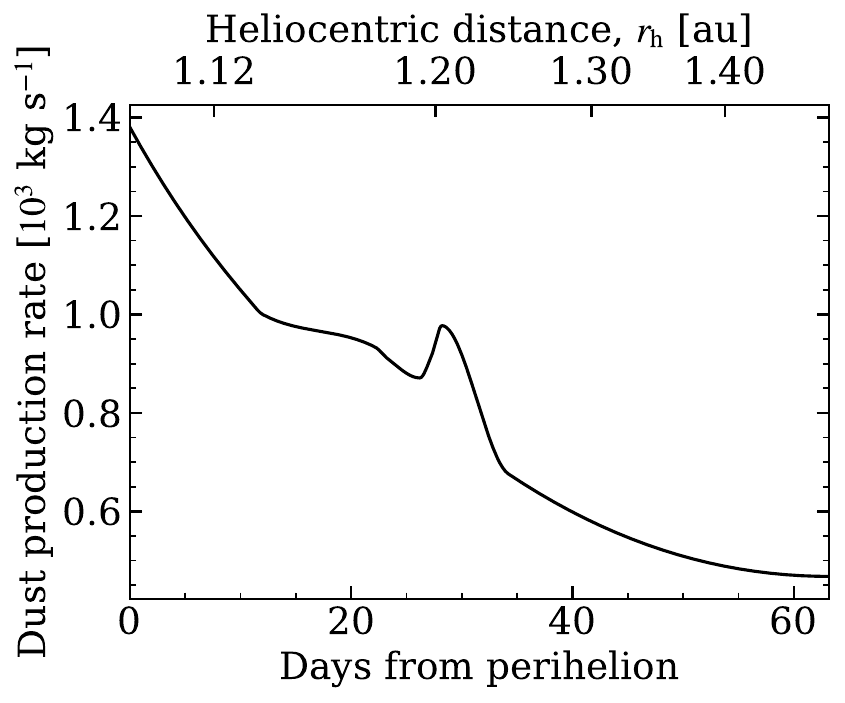}
    \caption{Modeled post-perihelion dust-production rate as a function of time from perihelion. The early-February enhancement is superposed on the secular decline.}
    \label{model}
\end{figure}

The dust-production history corresponding to the representative solution is shown in Fig.~\ref{model}. On longer timescales, the modeled production rate declines steadily after perihelion, from approximately
$1.4\times10^{3}~{\rm kg\,s^{-1}}$ near perihelion to
$\sim4.6\times10^{2}~{\rm kg\,s^{-1}}$ about 60 days later.
Superposed on this secular decline, however, the production history
shows a temporary enhancement in early February. After decreasing to
approximately $8.7\times10^{2}~{\rm kg\,s^{-1}}$, the production rate
rises to a local maximum of about $9.8\times10^{2}~{\rm kg\,s^{-1}}$ around 2023 February 9, before returning to the long-term declining trend. In this representative solution, this corresponds to a short-lived enhancement of roughly 10--15\% relative to the immediately preceding production level. We also tested whether the observations could be reproduced by a production history without this temporary enhancement. With the other model assumptions unchanged, a smooth declining history failed to reproduce the multi-epoch observations with the same level of consistency, suggesting that the observations are better described by a temporary departure from the secular decline within the adopted model framework.

Integrating the production history from perihelion to the last epoch yields a cumulative dust mass loss of approximately $4.3\times10^{9}$~kg over the modeled interval. To characterize the underlying secular decline, we further fitted the post-perihelion production history with a heliocentric-distance dependence of the form
$\dot{M}_{\rm d}\propto r_{\rm H}^{-k_{\rm post}}$, excluding the short-lived early-February enhancement. The resulting index is $k_{\rm post}\sim3.3$, indicating a relatively steep decrease in dust production as the comet receded from the Sun.  The derived slope is comparable to that associated with the  water-ice sublimation, whose activity gradients typically correspond to indices in the range of $3.4$ to $14.5$ \citep{jewitt2025preperihelion}.


%
%

\subsection{A candidate short-lived dust-enhancement event}
\label{sec:dust_enhancement}
\begin{figure}
	\centering      \includegraphics[width=0.4\columnwidth]{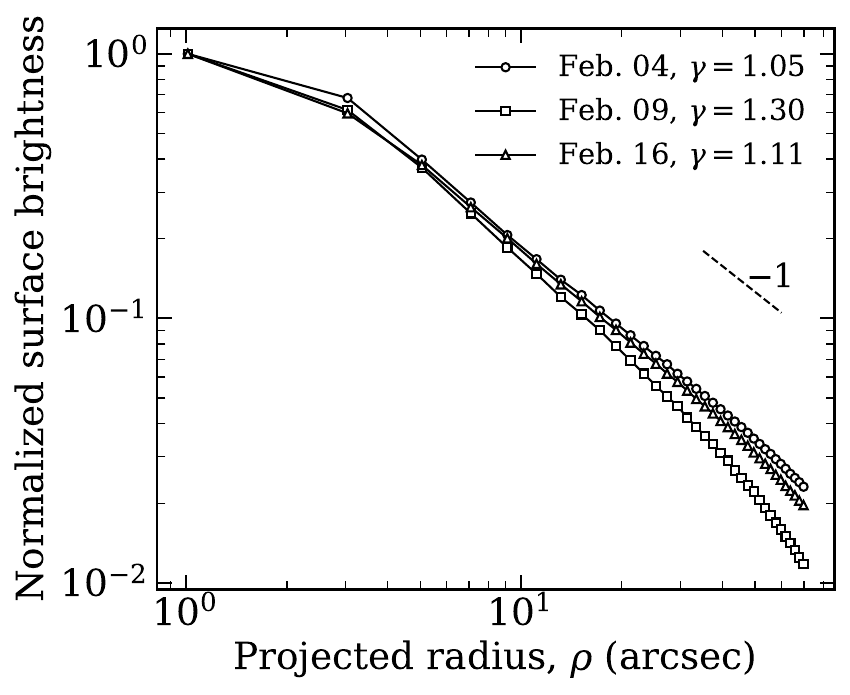}
	\caption{Normalized radial surface-brightness profiles on 2023 February 4, 9, and 16. The fitted exponents are $\gamma=1.05$, 1.30, and 1.11, respectively. The dashed reference line shows $I(\rho)\propto\rho^{-1}$.}
	\label{fig:radial_profile}
\end{figure}

The local maximum in the modeled dust-production history around 9 February suggests a brief enhancement superimposed on the post-perihelion decline. To examine whether this enhancement was accompanied by a corresponding change in the coma structure, Fig.~\ref{fig:radial_profile} compares the normalized radial surface-brightness profiles obtained on 4, 9, and 16 February, before, near, and after the modeled maximum. These profiles trace changes in the radial distribution of scattering material over the same period. We describe the profiles using $I(\rho)\propto\rho^{-\gamma}$, where $\rho$ is the projected distance from the nucleus. For a steady, spherically symmetric dust outflow at constant speed and with unchanged grain scattering properties, the dust number density decreases as the inverse square of the cometocentric distance. Integration along the line of sight then gives $I(\rho)\propto\rho^{-1}$, corresponding to $\gamma=1$ \citep{jewitt1987surface}. 

At all three epochs, the fits were restricted to projected distances beyond 4000 km, well outside the physical scale corresponding to the largest seeing FWHM among the observations. The measured slopes thus characterize the resolved coma outside the seeing-dominated central region. The 4 February profile, with a fitted exponent of $\gamma=1.05\pm0.08$, is close to this steady-state expectation. On 9 February, the profile steepens to $\gamma=1.30\pm0.09$. Its normalized brightness decreases more rapidly with radius than on either adjacent epoch, indicating a larger inner-to-outer coma brightness contrast. 

Following an increase in emission, the inner coma responds first, while material at larger distances retains the imprint of earlier activity. A temporary increase in the dust supply can therefore produce a centrally concentrated profile before the newly emitted material spreads farther into the coma. By 16 February, the exponent decreases to $\gamma=1.11\pm0.06$, approaching its value on 4 February. The return toward the pre-enhancement radial profile, together with the contemporaneous maximum in the modeled dust-production rate, is consistent with a brief increase in dust supply followed by outward redistribution, superposed on the overall post-perihelion decline.

\subsection{Modeling the inner-coma H$_2$O temperature structure}
\label{sec:icy_grains}

During the candidate dust-enhancement interval discussed in
Sect.~\ref{sec:dust_enhancement}, spatially resolved H$_2$O
observations were obtained with iSHELL at the NASA Infrared Telescope
Facility on 2023 February 9. The rotational-temperature profile shows
an off-nucleus warm region displaced toward the antisunward side and
more gradual cooling in that direction, features that were interpreted
as being consistent with sublimation from icy grains \citep{roth2026coma}. JWST observations on 2023 February 28 and March 1 also showed higher H$_2$O rotational temperatures on the antisunward side of the coma than on the sunward side \citep{milam2026jwst}.
These observations probe the inner few hundred kilometers and
complement the larger-scale dust profiles discussed above. Motivated by
this interpretation, we tested whether a distributed H$_2$O source
preferentially directed toward the antisunward side of the coma can
reproduce the observed spatial structure of the rotational-temperature
profile.

To model this structure, we represent the coma as the sum of nucleus-released H$_2$O and an axisymmetric distributed component concentrated toward the projected antisolar direction. The distributed source is described by a parameterized radial release profile, characterized by the effective half-release distance $r_{50}$, within which half of the grain-supplied water is released. We construct a density-weighted rotational-temperature profile using phenomenological temperature prescriptions for the two components, together with line-of-sight integration and the observational response. The full model formulation and fitting procedure are described in Appendix~\ref{app:h2o_model}.

Fig.~\ref{fig:grain_model_water} compares the representative solution with a no-grain control that retains the same background-temperature prescription and allows the offset to vary. The distributed-source model can reproduce the broad displacement of the warm region toward the antisunward side, whereas the no-grain control remains centered on the nucleus. This comparison suggests that an asymmetric distributed H$_2$O source can account for the observed displacement within the adopted excitation prescription.

Fig.~\ref{fig:grain_model_water} shows the profiled fit statistic obtained after minimizing over the remaining fitted parameters. The minimum occurs at $r_{50}\sim284$~km, with $\Delta\chi^2\leq1$ over approximately 251--302~km. A broader tail toward larger scales is also allowed, with $\Delta\chi^2\leq9$ extending over approximately 209--539~km. These ranges describe the profile of the fit statistic rather than formal confidence intervals. The calculation therefore favors an effective H$_2$O-release scale of a few hundred kilometers, conditional on the assumed source geometry and excitation prescription. The dust enhancement and the antisunward H$_2$O warm region were observed during the same interval, but the observations do not establish a common release event. We compare the fitted half-release distance with grain sublimation calculations below.

\begin{figure*}
	\centering
	\includegraphics[width=0.49\textwidth]{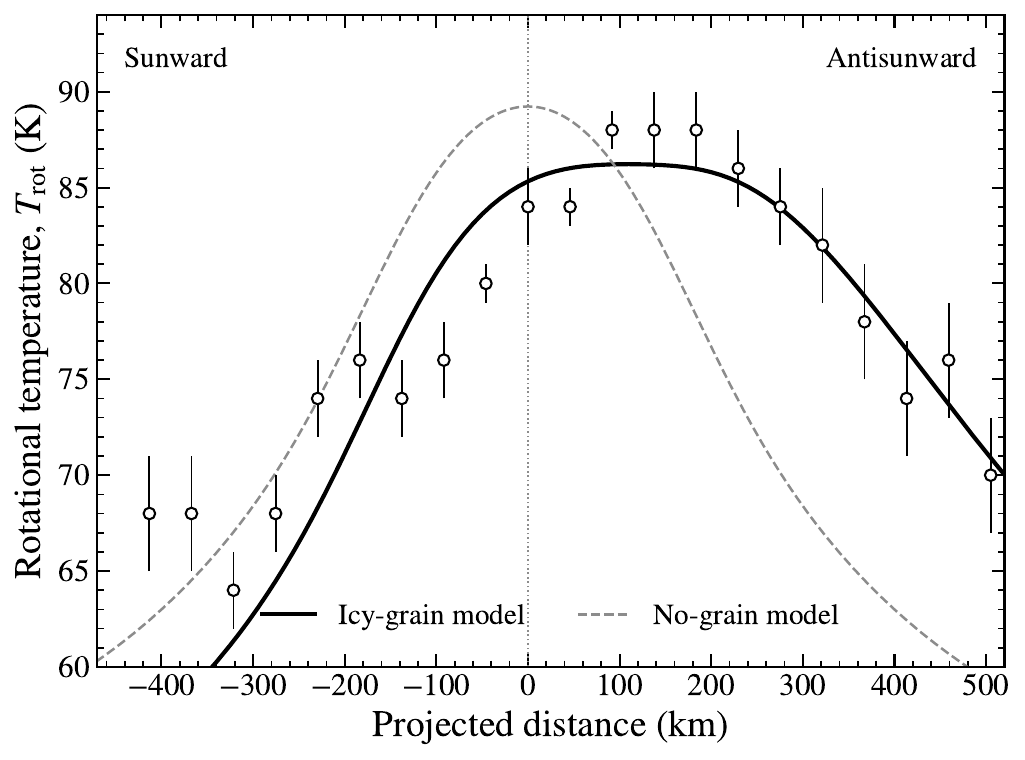}
	\hfill
	\includegraphics[width=0.49\textwidth]{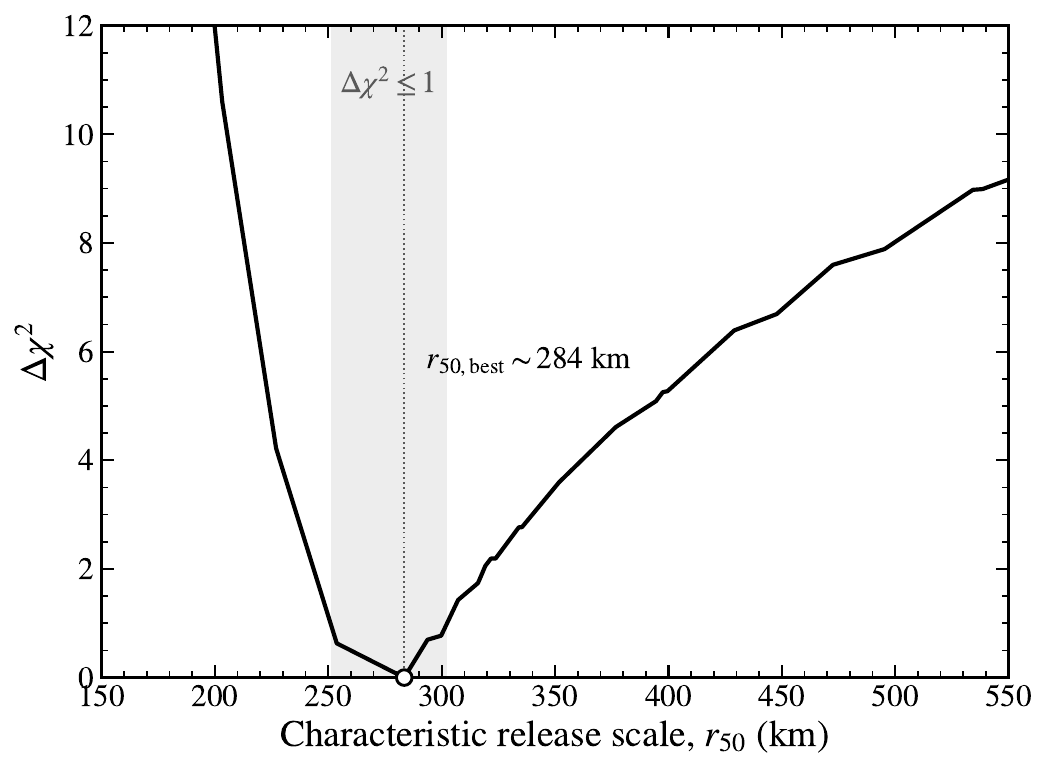}
	
	\caption{
		Left: H$_2$O rotational-temperature profile along the projected Sun–comet direction. Open circles and error bars show the measurements and their reported uncertainties from \citet{roth2026coma}. The solid black curve shows the best-fitting icy-grain model, and the dashed gray curve shows the no-grain model. Positive projected distances correspond to the antisunward direction.
		Right: Profiled $\Delta\chi^2$ as a function of the effective half-release distance $r_{50}$, with a minimum near $r_{50}\sim284$ km.
	}
	\label{fig:grain_model_water}
\end{figure*}

\subsection{Sublimation of icy grains}
\label{Tail Dynamical Modelling}
To assess the physical properties of icy grains consistent with the effective H$_2$O half-release distance inferred from the distributed-source model, we apply the optical-mixing, radiative-equilibrium, and sublimation framework of \citet{liu2026dust}. The calculations are performed at a fixed heliocentric distance of $r_{\rm H}=1.20$~au, corresponding to the heliocentric distance of C/2022 E3 during the iSHELL observations on 2023 February 9. The calculations consider compact spherical grains with initial radii $0.1\leq a_0\leq1000~\mu$m and carbon volume fractions $f_{\rm C}=0$, 0.001, 0.01, and 0.10. Water ice is treated as the host material, with absorbing carbon inclusions incorporated through Maxwell--Garnett effective-medium mixing. Absorption efficiencies are calculated using Mie theory, with a geometric-optics approximation at large size parameters. The equilibrium grain temperature is obtained by balancing absorbed sunlight against thermal emission and sublimation cooling, and the resulting temperature-dependent radius-loss rate is integrated as the grain shrinks.

\begin{figure*}
	\centering
	\includegraphics[width=0.49\columnwidth]{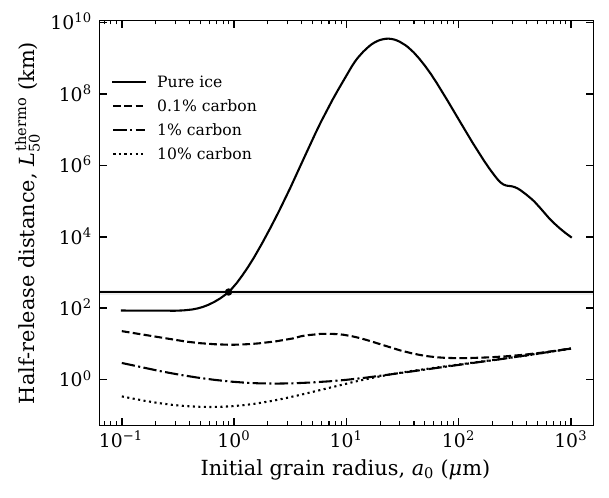}
	\hfill
	\includegraphics[width=0.49\columnwidth]{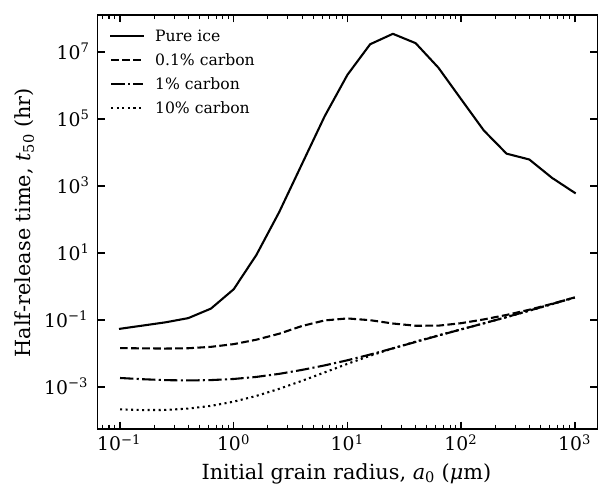}
	\caption{Thermophysical evolution of sublimating icy grains on 2023 February 9. Left: half-release distance $L_{50}^{\rm thermo}$ as a function of initial grain radius for the adopted grain compositions and size-dependent ejection velocity. The horizontal line marks the preferred distributed-source scale, $r_{50}=284$~km. Right: corresponding half-release time $t_{50}$ as a function of initial grain radius for the same grain compositions.}
	\label{fig:grain_L50}
\end{figure*}

For a direct comparison with the distributed-source constraint, we define $t_{50}$ as the time required for a grain to release half of its initial sublimatable water mass. Under the adopted homogeneous-mixture approximation, the grain composition remains fixed during erosion and the remaining water mass scales as $a^3$, such that half release occurs at $a=2^{-1/3}a_0$. This treatment does not account for the development of a refractory mantle. We assign each grain a size-dependent ejection speed following the prescription adopted in the dust-dynamical model, $v_{\rm ej}(a_0)=139(a_0/1~\mu{\rm m})^{-1/2}~{\rm m~s^{-1}}$, and assume that the assigned speed remains constant after ejection. The corresponding thermophysical half-release distance is
\begin{equation}
L_{50}^{\rm thermo}(a_0)=v_{\rm ej}(a_0)t_{50}(a_0).
\label{eq:thermo_L50}
\end{equation}
Fig.~\ref{fig:grain_L50} shows $L_{50}^{\rm thermo}$ and $t_{50}$ as functions of the initial grain radius in the left and right panels, respectively. For pure-ice grains, the preferred source scale of $r_{50}=284$~km can be matched by $a_0\sim1~\mu$m under the adopted ejection-speed prescription. At the preferred solution, the corresponding ejection speed is approximately $139~{\rm m~s^{-1}}$ and the half-release time is $t_{50}\sim0.54$~hr. 

Adding carbon increases the grains' solar absorption and shortens their calculated half-release times and distances. For all three nonzero carbon fractions considered, $L_{50}^{\rm thermo}$ remains below the preferred $r_{50}=284$~km throughout the sampled size range. Among the compositions tested, the effective release scale can therefore be matched by pure-ice grains with initial radii of order $1~\mu$m, under the adopted ejection-speed prescription.

\subsection{Water budget and constraints on nucleus activity}
\label{Water budget and constraints on nucleus activity}
The thermophysical calculations above suggest that, under the adopted assumptions, near-micron icy grains can reproduce the characteristic scale of the distributed H$_2$O source. We next consider how much water such grains could contribute to the total production. On 2023 February 9, the effective scattering cross-section inside the $\rho=4000$~km aperture was $C_e=(1.58\pm0.06)\times10^3$~km$^2$. As an extreme case, we assign this entire cross-section to pure icy grains. Because $C_e$ was derived using the photometric properties adopted for the bulk coma, its conversion to the geometric cross-section of ice grains is uncertain. We therefore adopt $C_{\rm ice}=C_e$ as a conservative upper bound, since pure ice has a higher albedo than bulk dust.

For the preferred grain solution, $a_0\sim1~\mu$m, $v_{\rm ej}\sim139$~m~s$^{-1}$, and $t_{50}\sim0.54$~hr. Identifying $C_{\rm ice}$ with the initial geometric cross-section of identical pure-ice grains gives an initial ice mass of $\sim1.6\times10^6$~kg. Loss of half this mass over $t_{50}$ corresponds to a mean water mass-loss rate of $\sim4.2\times10^2$~kg~s$^{-1}$, or $Q_{\rm ice}\sim1.4\times10^{28}$~s$^{-1}$. This is an average over the first half of the grain sublimation history and is not necessarily equal to the instantaneous water-production rate in the coma. The direct H$_2$O measurements on February 9 span $(6.1$--$8.4)\times10^{28}$~s$^{-1}$, with a representative value of $7.5\times10^{28}$~s$^{-1}$ \citep{roth2026coma}. This estimate therefore corresponds to an upper-limit contribution of approximately 19\% of the observed water production under the assumptions above. The instantaneous contribution of these grains also depends on the grain-release history.

For comparison with the nucleus, we consider a two-component water budget in which the modeled near-micron grains provide the distributed contribution and the remainder comes directly from the nucleus. The corresponding nucleus production would then be $\sim6.1\times10^{28}$~s$^{-1}$, equivalent to a water mass-loss rate of $\sim1.8\times10^3$~kg~s$^{-1}$. The equilibrium sublimation flux from the nucleus is estimated from

\begin{equation}
\frac{F_{\odot}}{r_{\rm H}^{2}}(1-A)=\chi\left[\epsilon\sigma T^{4}+F_sL_s(T)\right],
\label{eq:nucleus_energy_balance}
\end{equation}

\noindent
With $A=0.04$, $\epsilon=0.9$, $\chi=2$, and $r_{\rm H}=1.20$~au, we obtain $T\sim197$~K and $F_s\sim1.33\times10^{-4}$~kg~m$^{-2}$~s$^{-1}$. This nucleus production rate would require an active area of $\sim13.7$~km$^2$ under the adopted thermal model. If the entire sunlit hemisphere is active, this corresponds to a spherical nucleus radius of $\sim1.5$~km. This radius is conditional on the adopted two-component water budget and thermal model. A smaller active fraction would require a larger nucleus, whereas additional distributed H$_2$O sources would reduce the production assigned to the nucleus. In this interpretation, the near-micron icy grains provide a modest distributed component while nucleus sublimation supplies most of the observed water.

The contemporaneous dust and water production rates give a dust-to-water mass-loss ratio of $\dot{M}_{\rm d}/\dot{M}_{\rm H_2O}\sim0.5$. Comparable values have been reported for other active comets. For example, C/2020 F3 (NEOWISE) showed ratios of about 0.4--0.9 \citep{biver2022observations}, while values of approximately 0.5 and 0.3 have been inferred for 358P/PANSTARRS and 238P/Read \citep{hsieh2025volatile,kelley2023spectroscopic}, respectively. The value inferred for C/2022 E3 therefore lies within the observed cometary range. The inferred ratio is consistent with an important contribution from water sublimation to the mass-loss budget at this epoch, with the modeled dust population contributing less mass than H$_2$O. We caution that this coma production ratio is sensitive to the assumed grain-size distribution, density, and maximum particle size, and should not be interpreted directly as the refractory-to-ice ratio of the nucleus.

\subsection{Comparison of pre- and post-perihelion activity}
\label{sec:perihelion_comparison}
Combining the pre-perihelion results from Paper~\citetalias{liu2024unraveling} with the present work provides a more complete picture of the activity evolution of comet E3 across perihelion. Before perihelion, the estimated dust-production rate increased from $241 \pm 3$ to $476 \pm 9$ kg s$^{-1}$ between July and October 2022, as the heliocentric distance decreased from 2.86 to 1.83 au. After perihelion, our representative dust-dynamical model indicates a decline from approximately $1.4 \times 10^3$ kg s$^{-1}$ near perihelion to $4.6 \times 10^2$ kg s$^{-1}$ about 60 days later. A power-law fit of the form $\dot{M}_{\rm d}\propto r_{\rm H}^{-k}$ to the published pre-perihelion production rates yields $k_{\rm pre}\sim1.6$, compared with $k_{\rm post}\sim3.3$ outside the candidate early-February enhancement. The difference between the inbound and outbound indices is consistent with an asymmetry in the heliocentric dependence of dust activity across perihelion. The shallower inbound and steeper outbound gradients are broadly consistent with the approximately inverse-square dependence expected for sublimation of more volatile ices such as CO and CO$_2$ \citep{jewitt2025preperihelion}, and the stronger heliocentric dependence of H$_2$O sublimation \citep{marshall2019interpretation}, respectively. These differences may therefore reflect changes in the relative contributions of different sublimation processes to dust activity across perihelion.

The particle constraints from Paper~\citetalias{liu2024unraveling}, including the significant contribution of relatively large grains to the dust tail, the presence of 0.1--1 mm grains near the nucleus, and the gas-driven ejection velocity dependence $v_{\rm ej}\propto a^{-1/2}$, provide the dynamical basis for the present dust model. Based on this dust-dynamical model and the multi-epoch observations, we identified a candidate short-lived enhancement in dust production of approximately 10--15\% around February 9, 2023, further supported by the contemporaneous steepening of the radial surface-brightness profile. At the same epoch, the H$_2$O rotational-temperature profile exhibited an antisunward-displaced warm region, which can be reproduced by an asymmetric distributed water source. Our thermophysical calculations further suggest that sublimating icy grains with initial radii of approximately 1 $\mu$m could account for the inferred water-release scale. The water-to-dust mass-production ratio was approximately 0.8 in October 2022, based on Paper~\citetalias{liu2024unraveling}, compared with $\sim 2$ on February 9, 2023. This difference may reflect a greater relative contribution from H$_2$O sublimation at smaller heliocentric distances, consistent with the activity gradients discussed above, while sublimating icy grains may provide an additional source of water within the coma.

The nucleus-size constraints from the two studies are compatible. Paper~\citetalias{liu2024unraveling} derived a sublimation-based lower radius limit of approximately 0.81 km and a photometric upper limit of approximately 2.79 km. Accounting for the modeled icy-grain contribution, the February 9 water budget implies a minimum nucleus radius of approximately 1.5 km, assuming a fully active sunlit hemisphere under the adopted thermal model. This estimate falls within the pre-perihelion constraints. A larger contribution from distributed coma sources would allow a smaller nucleus, whereas a lower active fraction would require a larger nucleus to sustain the water production attributed to the nucleus.

\section{Conclusions}
\label{CONCLUSIONS}
We analyzed the post-perihelion activity of comet C/2022 E3 (ZTF) using ZTF imaging obtained from 2023 January 23 to March 17 together with published spatially resolved H$_2$O observations from February 9. Our principal results are as follows.

1. The effective scattering cross-section declined by factors of approximately 2.4--2.9 within projected aperture radii of 4000--16000~km. A representative time-dependent dust model gives a decline in production from $\sim1.4\times10^3$~kg~s$^{-1}$ near perihelion to $\sim4.6\times10^2$~kg~s$^{-1}$ about 60 days later, with a model-dependent cumulative dust loss of $\sim4.3\times10^9$~kg. Outside the early-February enhancement, the modeled production varies approximately as $\dot{M}_{\rm d}\propto r_{\rm H}^{-3.3}$.

2. A candidate short-lived dust enhancement is suggested around February 9, when the modeled production increased by about 10--15\% and the radial surface-brightness profile steepened from $\gamma=1.05\pm0.08$ on February 4 to $1.30\pm0.09$ on February 9. The changes are consistent with a temporary increase in dust supply to the inner coma.

3. The contemporaneous H$_2$O temperature structure can be reproduced by an asymmetric distributed source with a preferred effective half-release distance near $r_{50}\sim284$~km. The distributed H$_2$O source and dust enhancement were inferred during the same interval, although the observations do not establish a common origin.

4. Under the adopted thermophysical and ejection-speed assumptions, pure-ice grains with initial radii of order $1~\mu$m can match this effective release scale. Treating the entire February 9 scattering cross-section within 4000~km as the initial geometric cross-section of such grains gives a mean H$_2$O production rate over one half-release time of $\sim1.4\times10^{28}$~s$^{-1}$, equivalent to approximately 19\% of the representative measured rate. If this estimate is assigned to the contemporaneous distributed contribution, the remaining water production requires a nucleus active area of $\sim13.7$~km$^2$, corresponding to a radius of $\sim1.5$~km for a fully active sunlit hemisphere in the adopted thermal model.
\\

\begin{acknowledgments}
The work is supported by the Science and Technology Development Fund (FDCT) of Macau (grant Nos. 0008/2024/AKP, 0034/2024/AMJ, 0008/2024/ITP1, 002/2024/SKL, 0002/2025/AKP), the National Key Research and Development Program of China (grant No.2024YFE0201000), and the National Natural Science Foundation of China (No.~12472048).

\end{acknowledgments}

\appendix

\section{Distributed H$_2$O Source and Rotational-Temperature Model}
\label{app:h2o_model}

We describe the phenomenological model used to reproduce the spatially resolved H$_2$O rotational-temperature profile obtained on 2023 February 9. The model includes water released directly from the nucleus and an asymmetric distributed component representing sublimation from icy grains.

The grain contribution is represented by an axisymmetric distributed H$_2$O source whose symmetry axis lies in the plane of the sky along the projected antisolar direction. Motivated by scale-length descriptions of extended coma sources \citep{haser1957distribution,cottin2008distributed,cordiner2023gas}, we adopt a normalized gamma-shaped kernel for the solid-angle-integrated radial release profile,

\begin{equation}
\frac{dQ_g}{dr}
=
\frac{Q_g}{L_g\Gamma(k+1)}
\left(\frac{r}{L_g}\right)^k
\exp\left(-\frac{r}{L_g}\right),
\label{eq:grain_release}
\end{equation}

where $r$ is the cometocentric distance, $Q_g$ is the total H$_2$O production rate supplied by the grain population, $L_g>0$ is a radial scale parameter, and $k\geq0$ controls the shape of the release profile. The normalization ensures that $\int_0^\infty (dQ_g/dr)\,dr=Q_g$. For $k=0$, the prescription reduces to an exponential radial release law. For $k>0$, the release per unit radial distance vanishes as $r\rightarrow0$ and reaches a maximum at $r=kL_g$. This kernel describes the effective spatial release profile of the grain population rather than the sublimation history of an individual grain.

The cumulative fraction of grain-supplied water released within radius $r$ is $P(k+1,r/L_g)$, where $P$ is the regularized lower incomplete gamma function. For steady radial outflow at a constant speed $v_{\rm gas}$, neglecting H$_2$O photodestruction, the number densities are

\[
n_n(r)=\frac{Q_n}{4\pi v_{\rm gas}r^2},
\qquad
n_g(r,\psi)=
\frac{Q_gW(\psi)P(k+1,r/L_g)}
{4\pi v_{\rm gas}r^2},
\]

where $Q_n$ is the nucleus H$_2$O production rate and $\psi$ is the angle measured from the antisunward symmetry axis. The angular weighting is prescribed as

\[
W(\psi)=
\frac{\exp[-\psi^2/(2\sigma_\theta^2)]}{\mathcal{N}},
\]

with $\sigma_\theta=45^\circ$ and

\[
\mathcal{N}=
\frac{1}{2}
\int_0^\pi
\exp[-\theta^2/(2\sigma_\theta^2)]
\sin\theta\,d\theta,
\]

such that $\int W(\psi)\,d\Omega=4\pi$.

We characterize the distributed source by the effective half-release distance $r_{50}$, defined by

\begin{equation}
P\left(k+1,\frac{r_{50}}{L_g}\right)=\frac{1}{2}.
\label{eq:grain_r50}
\end{equation}

This is the radial distance within which half of the water supplied by the modeled grain population has been released. It is distinct from the projected temperature-peak position and from the distance at which an individual grain is completely depleted.

We describe the rotational-temperature structure phenomenologically.
The nucleus component follows
$T_n=T_{\rm floor}+\eta(T_{\rm bg}-T_{\rm floor})$,
where $T_{\rm bg}=T_0(1+r/r_T)^{-\alpha}$ is a declining
background temperature and
$\eta=[1+(r/r_{\rm nlte})^{\beta_{\rm nlte}}]^{-1}$
controls the radial weighting of the temperature excess above
$T_{\rm floor}$. Here, $T_{\rm floor}=30\,\mathrm{K}$ represents the prescribed asymptotic lower limit of the rotational temperature at large cometocentric distances in our phenomenological excitation model. 
We fix $T_0=85$~K, $r_T=100$~km, $\alpha=0.15$, $r_{\rm nlte}=500$~km, and
$\beta_{\rm nlte}=2$ throughout the fitting.
Water released by grains is assigned $T_g=T_n+\eta\Delta T_g$,
where $\Delta T_g$ sets the amplitude of the effective temperature
contrast between the two gas components.
This prescription does not calculate grain-to-gas heat transfer
or explicitly solve the molecular level populations.

We integrate the temperature-weighted and total H$_2$O number densities along the line of sight and apply the same observational response to both before taking their ratio:

\begin{equation}
T_{\rm mod}(x)=
\frac{
\mathcal{O}\left[\int(n_nT_n+n_gT_g)\,dz\right]
}{
\mathcal{O}\left[\int(n_n+n_g)\,dz\right]
}
+\delta T_0.
\label{eq:trot_forward}
\end{equation}

Here $x$ is the projected distance along the slit, positive toward the antisunward side, and $z$ is the line-of-sight coordinate. The operator $\mathcal{O}$ includes convolution with a two-dimensional Gaussian PSF, integration across the finite slit width, and spatial-bin averaging. We adopt a seeing FWHM of $0.7''$, a slit width of $0.75''$, and an extraction-bin width of $0.167''$. At the adopted geocentric distance of $\Delta=0.375$ au, $1''\simeq272$ km, so these angular scales correspond to approximately 190, 204, and 45 km, respectively. The additive offset $\delta T_0$ accommodates differences in the absolute temperature normalization. The resulting profile is a density-weighted approximation to the rotational temperature inferred from molecular emission.

We explored the distributed-source scale and shape parameters and, for each trial model, optimized the non-negative amplitude $\Delta T_g$ and the offset $\delta T_0$ against the measured rotational-temperature profile. The no-grain control retains the same background-temperature prescription and allows the offset to vary. To constrain $r_{50}$, we minimized the fit statistic over the remaining fitted parameters at each trial half-release distance. The resulting model comparison and profiled fit statistic are presented in Fig.~\ref{fig:grain_model_water}.

\bibliographystyle{aasjournalv7}
\bibliography{sample701}

\end{document}